# Piezoelectric enhancement in ScAlN by Schottky vacancy pairs: Elastic softening and configuration-dependent polarization response

Ryotaro Sahashi[1], Po-Yen Chen[1], and Teruyasu Mizoguchi[1,2]*

[1] *Department of Materials Engineering, The University of Tokyo, Bunkyo, Tokyo 113-8656, Japan*

[2] *Institute of Industrial Science, The University of Tokyo, Meguro, Tokyo 153-8505, Japan*

*E-mail: teru@iis.u-tokyo.ac.jp

Sc alloying enhances the piezoelectric response of AlN thin films, but whether vacancy pairs can further modify the response within a given alloy host, and how this depends on their local configuration, remains unclear. We combined a machine-learning force field with a structure-dependent Born effective charge model to sample thermal motion under strain and to resolve the longitudinal thin-film piezoelectric coefficient into elastic, polarization, and atom-resolved contributions. In a 25.0% Sc host, representative Al–N and Sc–N Schottky vacancy pairs enhanced the coefficient by similar amounts (approximately 13% at 250 K) through different balances of elastic softening and polarization response. All 32 configurations examined at 0 K softened longitudinally, yet their piezoelectric coefficients either increased or decreased. For the representative pairs, the change in the polarization response extended over several neighbor shells. These results show that the configuration-dependent polarization response determines whether vacancy-induced softening enhances piezoelectricity within a common alloy host.

# 1. Introduction

Piezoelectric thin films, which convert electrical signals into mechanical vibrations and vice versa, are essential for broadband wireless communication and miniaturized sensors. Among them, aluminum nitride (AlN) can be grown on semiconductor substrates and has been used in acoustic resonators and vibration energy harvesters,[1,2] because it is compatible with complementary metal-oxide-semiconductor (CMOS) processes and has low dielectric loss and a high breakdown field, although its piezoelectric coefficient is smaller than those of ZnO and $Pb(Zr,Ti)O_3$.[3,4] Alloying AlN with Sc increases its piezoelectric response and electromechanical coupling,[5,6] and high-frequency thin-film acoustic resonators based on wurtzite $Sc_xAl_{1-x}N$ (ScAlN) have been developed to exploit these properties.[7,8] However, a higher Sc concentration also tends to cause abnormally oriented grains and a mixed rocksalt phase, depending on the deposition and annealing conditions.[9–11] A route to enhance the response at a fixed Sc concentration is therefore of practical value. Although ScAlN is also ferroelectric at high Sc concentrations, this study treats it as a piezoelectric material and considers the linear response of films with a fixed polarization direction.

First-principles calculations have attributed the Sc-induced enhancement to an increased strain sensitivity of the internal atomic coordinates and a reduced longitudinal elastic constant.[12,13] Calculations that treat disordered cation arrangements have further shown that different local bonding environments shape the average response of the alloy.[14,15] In thin films, the piezoelectric coefficient is also affected by in-plane clamping by the substrate,[16,17] and the crystal phase and microstructure vary with deposition and annealing conditions.[9–11] Oxygen incorporation has been observed in sputtered nitride films, and defect structures including cation vacancies have been reported in AlN.[18,19] First-principles calculations by Wang et al. showed that oxygen substituting for nitrogen in wurtzite $Al_{0.625}Sc_{0.375}N$ can enhance the longitudinal thin-film piezoelectric coefficient by decreasing $C_{33}$ and increasing $e_{33}$.[20] However, how much such defects change the piezoelectric coefficient, and how strongly this change depends on the local defect configuration, remain unclear. In this study, we focus on neutral Schottky vacancy pairs, each consisting of a cation vacancy and an adjacent nitrogen vacancy. Because the pair is charge-neutral and keeps the stoichiometry, it introduces no free carriers or compensating charges, so that the elastic and polarization responses can be compared directly with those of the host.

The longitudinal piezoelectric coefficient of a thin film, $d_{33,\mathrm{f}}$, depends on both the piezoelectric stress coefficient, which describes the polarization change per unit strain, and the elastic compliance, which describes how easily the film deforms. The internal-displacement part of the piezoelectric stress coefficient can further be expressed as a sum of the strain-induced displacements of individual atoms weighted by their Born effective charges (BECs).[21,22] Within this response theory, understanding the coefficient change caused by a defect requires determining the elastic and polarization responses separately for the host and defective systems and identifying the atoms responsible for the polarization difference. Which configurations raise the coefficient, and how far the influence of a defect extends, cannot be determined from the average coefficients of a composition series.

First-principles calculations provide a reference for these response quantities in specific configurations. A comparison at finite temperature, however, requires applying small positive and negative strains to each configuration and time-averaging to extract small response differences from thermal fluctuations. Repeating this procedure for large alloy cells makes both the force evaluations needed to generate trajectories and the BEC evaluations needed to estimate polarization changes along those trajectories computationally demanding. The introduction of machine learning into materials simulation has expanded atomic-level analyses that link structure and function.[23] Machine-learning force fields (MLFFs) have been applied to phase transitions of ferroelectrics and, through finite-field machine-learning molecular dynamics (FF-MLMD), to their electric-field responses,[24–28] and FF-MLMD has also been used to investigate field-induced structural changes and cooperative atomic motion in ScAlN.[29,30]

In this study, we use an MLFF based on the MACE architecture, trained on first-principles data, to obtain atomic motion and stress under strain, and the Equivar model to predict the BEC tensor of every structure along the same trajectories.[31,32] This combination allows the change in $d_{33,\mathrm{f}}$ caused by a vacancy pair to be separated into elastic and polarization contributions and traced down to individual atoms. We first validate the magnitude and mechanism of the response by comparing a defect-free composition series with experiments and previous first-principles calculations. We then compare Al–N and Sc–N vacancy pairs created in the same 25.0% Sc host and separate the defect-induced coefficient changes into elastic and polarization contributions. Finally, by examining 32 vacancy-pair configurations, we show that all of them soften the film but can either increase or decrease $d_{33,\mathrm{f}}$, and that the sign depends on the polarization response of the surrounding atoms. These results provide a criterion for judging whether a vacancy configuration enhances the piezoelectric response within a given alloy host.

# 2. Computational methods

## 2.1 Alloy structures and vacancy-pair configurations

Defect-free wurtzite ScAlN was modeled with 360-atom special quasirandom structures (SQSs)[33] with Sc concentrations $x = \mathrm{Sc}/(\mathrm{Sc} + \mathrm{Al})$ of 0, 12.5, 25.0, and 37.5%. A neutral Schottky vacancy pair was introduced by removing one Al (or Sc) atom and one adjacent N atom from the 25.0% Sc SQS, hereafter referred to as the host. These defects are denoted Al–N and Sc–N pairs, respectively. Each cell contained one vacancy pair.

Nearest-neighbor cation–N pairs, excluding those bonded along the $c$ axis, were relaxed in a fixed cell in a preliminary screening (405 Al–N and 135 Sc–N pairs), and the pairs of each type were ranked by energy. Structures were relaxed with the fast inertial relaxation engine (FIRE).[34] For each type, the six lowest-energy distinct configurations in the preliminary ranking and ten configurations randomly selected from the remainder (random seed 20261130), 16 in total, were fully relaxed at 0 K with respect to the atomic coordinates and all six cell components. The maximum-force convergence criteria were 0.01 eV/Å for the preliminary relaxation and 0.001 eV/Å for the full relaxation. For the Sc–N pair, the second- and third-ranked configurations in the preliminary screening relaxed to the same minimum as the first-ranked one. After removal of these duplicates, 16 Al–N and 16 Sc–N configurations were analyzed.

The first-ranked configuration of each type in the preliminary screening was used as the representative configuration at 250 K. These configurations are also included in the 0 K configuration set in Fig. 4(a); after full relaxation, they rank second (Al–N) and fourth (Sc–N) in energy. The positions of the representative pairs are shown in Fig. S1 in the online supplementary data, which displays the configurations immediately after the two atoms were removed from the host, whose atomic coordinates had been relaxed at 0 K in a fixed cell to a maximum force below $5 \times 10^{-4}$ eV/Å.

## 2.2 MLFF and BEC model

The MLFF was obtained by fine-tuning the MACE-MP-0 (large) foundation model[35] of the MACE architecture[31] on reference total energies and atomic forces for ScAlN obtained from density functional theory (DFT) calculations using the Vienna Ab initio Simulation Package (VASP).[36–39] For defect-free structures, only the atomic structures were taken from the dataset of Dong et al.,[40] and the reference energies and forces of all structures were obtained with the Perdew–Burke–Ernzerhof (PBE) functional[41] and a plane-wave cutoff energy of 520 eV. Defect structures were sampled by on-the-fly machine-learning molecular dynamics (MD)[42] in VASP for cells containing one vacancy pair, and only their atomic structures were used. All calculations used the projector augmented-wave (PAW) method[43,44] at the $\Gamma$ point.

BEC tensors were predicted with the Equivar model,[32] an equivariant graph neural network. The energies, forces, and BECs used to train the MLFF and the BEC model were taken from the same density functional perturbation theory (DFPT) calculations, so that both models are based on one consistent set of calculations. Those of defect-free structures were taken from a publicly available database of a previous study,[30] and those of defect structures were computed in this work by DFPT[45,46] in VASP with PAW–PBE potentials at the $\Gamma$ point, using a plane-wave cutoff energy of 520 eV and an electronic convergence threshold of $10^{-7}$ eV.

For the test sets, the mean absolute errors (MAEs) were 0.04–0.06 meV/atom for energies, 5.2–8.2 meV/Å for forces, and 0.011–0.028$e$ for BECs (Fig. S2). For the defect-free MLFF data, we followed the split of Dong et al. (1333 training and 331 test structures). Defect trajectories were divided into blocks of approximately 10 consecutive structures, which were assigned to the training and test sets at a ratio of 80:20. These comparisons show that, within the range of compositions and defect structures evaluated, the MLFF accurately reproduces DFT energies and forces, and the BEC model accurately reproduces DFPT BECs.

## 2.3 Finite-temperature response and thin-film piezoelectric coefficient

Throughout this paper, direction 3 is taken along the $c$ axis, which is the polar axis of the wurtzite structure and corresponds to the film-normal direction of the oriented films considered here. Strain $\eta$ and stress $\sigma$ are written in Voigt notation.

Reference cells at 250 K were prepared by averaging the stress over 4 ps after 2 ps of equilibration in fixed-cell MD and adjusting the cell using the 0 K elastic response. For the representative vacancy pairs, two types of reference cells were prepared: cells whose in-plane dimensions were relaxed for the defective system (in-plane-relaxed cells) and cells whose in-plane dimensions were matched to those of the host (host-clamped cells). For the additional configurations, the 250 K reference cells were obtained by applying the average thermal strain of the two representative configurations to the 0 K relaxed cells.

A longitudinal strain $\eta_3 = \varepsilon_{zz}$ and engineering shear strains $\eta_4 = 2\varepsilon_{yz}$ and $\eta_5 = 2\varepsilon_{xz}$ of ±0.2% were applied separately, and Langevin NVT MD was performed at 250 K with a time step of 1 fs, a friction coefficient of 0.01 $\mathrm{fs}^{-1}$, and the center of mass fixed. After 5 ps of equilibration, structures saved every 100 fs during the subsequent 10 ps were used to obtain time-averaged polarization, and the stress was averaged over the same interval. The main systems (the defect-free composition series and the representative vacancy pairs) were simulated three times with different initial conditions, and the additional configurations were simulated once each.

The polarization was approximated using the structure-dependent BECs and the displacements from a reference structure as

$$\tilde{P}_\alpha = \frac{q_e}{\Omega} \sum_{i\beta} Z^*_{i,\alpha\beta} u_{i\beta} \tag{1}$$

where $q_e$ is the elementary charge, $\Omega$ is the cell volume, $Z^*_{i,\alpha\beta}$ is the BEC tensor of atom $i$ in units of $q_e$, and $u_{i\beta}$ is the displacement of atom $i$. The displacements were obtained as minimum-image displacements from a geometric reference based on the layered hexagonal structure (space group $P6_3/mmc$), from which the mean translation was subtracted. The reference structure was deformed with the cell while its fractional coordinates were kept fixed, and for defect cells, the cation and N sites corresponding to the vacancies were removed from it. In each frame, the average BEC tensor over all atoms was subtracted from each atomic BEC to satisfy the charge-neutrality sum rule. Following the Berry-phase formulation of polarization,[47] Eq. (1) was used as a polarization estimate that relates the displacement of each atom to its BEC.

With $J$ denoting the Voigt index of the applied strain, the piezoelectric stress coefficients and elastic constants were obtained from central differences as

$$\begin{aligned} e_{3J} &\simeq \frac{\langle \tilde{P}_3 \rangle_{+\eta_J} - \langle \tilde{P}_3 \rangle_{-\eta_J}}{2\eta_J}, \\ C_{IJ} &\simeq \frac{\langle \sigma_I \rangle_{+\eta_J} - \langle \sigma_I \rangle_{-\eta_J}}{2\eta_J} \end{aligned} \tag{2}$$

In Eq. (2), the central difference of the polarization was used directly. The geometric correction to the proper piezoelectric response vanishes for the longitudinal component and, for the shear components used here, is proportional to the in-plane polarization; it is therefore small for a polarization nearly parallel to the $c$ axis.[48]

For increments from the reference state, the in-plane strains are fixed ($\eta_1 = \eta_2 = \eta_6 = 0$), and the incremental stresses at the free surface under an applied electric field vanish ($\sigma_3 = \sigma_4 = \sigma_5 = 0$). Denoting the elastic block for the free components $F = (3,4,5)$ by $C_\mathrm{f}$ and defining $B = C_\mathrm{f}^{-1}$, the longitudinal thin-film piezoelectric coefficient is

$$d_{33,\mathrm{f}} = \sum_{r \in F} e_{3r} B_{r3} \tag{3}$$

where the indices of $B$ refer to the original Voigt components. Equation (3) applies the standard constitutive relation that yields piezoelectric strain coefficients from piezoelectric stress coefficients and elastic compliances[21] to the thin-film boundary conditions. All reported values of $d_{33,\mathrm{f}}$ were calculated from Eq. (3), including shear coupling. In the systems examined, $d_{33,\mathrm{f}}$ differed from $e_{33}/C_{33}$ by less than 0.08%; this longitudinal approximation, $d_{33,\mathrm{f}} \approx e_{33}/C_{33}$, was used only for the auxiliary estimate defined in Eq. (7).

## 2.4 Contribution decomposition and statistics

The difference in $d_{33,\mathrm{f}}$ between two systems A and B was partitioned symmetrically into a piezoelectric-stress term and a compliance term:

$$\Delta d_{33,\mathrm{f}} = \sum_{r \in F} \left[ \Delta e_{3r} \frac{B_{r3}^A + B_{r3}^B}{2} + \frac{e_{3r}^A + e_{3r}^B}{2} \Delta B_{r3} \right] \tag{4}$$

Equation (4) is a symmetric difference partition of the standard constitutive relation $d = eB$, and the two terms sum exactly to the coefficient difference. The piezoelectric-stress term represents the change in polarization per unit strain, whereas the compliance term represents the elastic softness that converts this polarization response into deformation. Separating the two terms allows comparison of different response pathways that lead to the same coefficient increase.

To analyze the polarization side further, the strain difference of the $c$-axis polarization was decomposed. Let $\langle\ \rangle_{\pm}$ denote time averages at $\pm\eta$, $\Delta X = X^+ - X^-$, and $\bar{X} = (X^+ + X^-)/2$. With $M_i^{\pm} = \sum_{\beta} \langle Z_{i,3\beta}^{*} u_{i\beta} \rangle_{\pm}$ denoting the dipole of atom $i$ divided by $q_e$ and $w^{\pm} = 1/\Omega^{\pm}$, the polarization difference in fixed-cell MD before the proper-response correction is

$$e_{33}^{\mathrm{raw}} = \frac{q_e}{2\eta} \sum_i (\bar{w} \Delta M_i + \bar{M}_i \Delta w) \tag{5}$$

Writing $Q_i^{\pm} = \sum_{\beta} \left( \langle Z_{i,3\beta}^{*} u_{i\beta} \rangle_{\pm} - \langle Z_{i,3\beta}^{*} \rangle_{\pm} \langle u_{i\beta} \rangle_{\pm} \right)$ for the BEC–displacement covariance and $u_{i\beta}^{\mathrm{aff}}$ for the affine displacement, the product difference identity gives

$$\begin{aligned} \Delta M_i = {} & \sum_{\beta} \overline{\langle Z_{i,3\beta}^{*} \rangle} \left( \Delta \langle u_{i\beta} \rangle - \Delta u_{i\beta}^{\mathrm{aff}} \right) + \sum_{\beta} \overline{\langle Z_{i,3\beta}^{*} \rangle} \Delta u_{i\beta}^{\mathrm{aff}} \\ & + \sum_{\beta} \Delta \langle Z_{i,3\beta}^{*} \rangle \overline{\langle u_{i\beta} \rangle} + \Delta Q_i \end{aligned} \tag{6}$$

Substituting Eq. (6) into Eq. (5) yields four terms that exactly reconstruct $e_{33}^{\mathrm{raw}}$: the non-affine mean-displacement term $e_{\mathrm{int}}$ (first term), the geometric term $e_{\mathrm{geom}}$ (second term together with $\bar{M}_i \Delta w$), the mean-BEC term $e_{\mathrm{chg}}$ (third term), and the covariance term $e_{\mathrm{cov}}$ ($\Delta Q_i$). The internal-strain contribution is defined as $e_{\mathrm{int}} + e_{\mathrm{geom}}$ and the BEC-variation contribution as $e_{\mathrm{chg}} + e_{\mathrm{cov}}$; the internal-strain contribution is thus an operational quantity that includes the geometric term, and the BEC-variation contribution includes both the strain-induced change in the mean BECs and the change in the thermal covariance. The symmetrically averaged BEC corresponds to the mean BEC near zero strain to the order of the symmetric difference but is distinct from BECs obtained directly from an unstrained trajectory. At 0 K, the zero-strain BECs of each relaxed system were held fixed and applied to the structures relaxed at $\pm\eta$; the resulting polarization difference was taken as the internal-strain contribution, and its difference from the total response obtained with structure-dependent BECs as the BEC-variation contribution. For comparison with previous first-principles results for AlN, the 0 K total response was further divided into a clamped-ion term, obtained with strain-dependent BECs for atoms at the affine positions, the internal-strain term, and a cross term defined as the remainder.

As an auxiliary estimate that varies only the displacement/geometric side and the longitudinal elastic constant, we used

$$R_{C+I} = 100 \left[ \frac{\dfrac{e_{33,p} + \Delta e_I}{C_{33,v}}}{\dfrac{e_{33,p}}{C_{33,p}}} - 1 \right] \tag{7}$$

where $p$ and $v$ denote the host and the defective system and $\Delta e_I$ is the defect-induced change in the internal-strain contribution; the BEC-variation contribution is fixed to that of the host. This estimate is based on the longitudinal approximation and was used only for systems in which the shear coupling was confirmed to be small.

To examine the spatial distribution of the vacancy-pair effect, the defect-induced change in $e_{33}$ was resolved into atomic contributions $\Delta e_{33,i}$. Each remaining atom in the defective cell was mapped to its parent site in the host, and the contribution of the same site in the host was subtracted; for the two removed atoms, their host contributions were added with a negative sign at zero distance. The distance $\rho_i$ of atom $i$ was defined as the shorter of the minimum-image distances from its site on the reference lattice to the two vacancy sites. The cumulative change $\Delta e_{33}(r) = \sum_{\rho_i \le r} \Delta e_{33,i}$ equals the macroscopic coefficient difference when all atoms are included.

Results for the main systems are reported as the mean and standard deviation (SD) over three runs. Comparisons between different compositions and between defective and host systems were treated as independent samples, and the spread of a coefficient difference was obtained as the root sum of squares of the SDs of the two systems. Enhancement ratios $R = 100(\bar{d}_v / \bar{d}_p - 1)$ were calculated from the ratio of the mean values, and their spreads were obtained by first-order error propagation of the relative spreads of the two systems. The positive- and negative-strain runs of the same system used common random numbers. For the two reference-cell preparations of the same defect, differences between paired runs with identical atom ordering and common random numbers were evaluated. For the additional configurations, each trajectory was divided into five time blocks, and the standard error (SE) of the block means was combined with the run-to-run SD of the host in the error propagation; this combined measure is reported separately from the SDs of the main systems.

# 3. Results and discussion

## 3.1 Reproduction of Sc-induced piezoelectric enhancement

For defect-free ScAlN, the calculations at 250 K

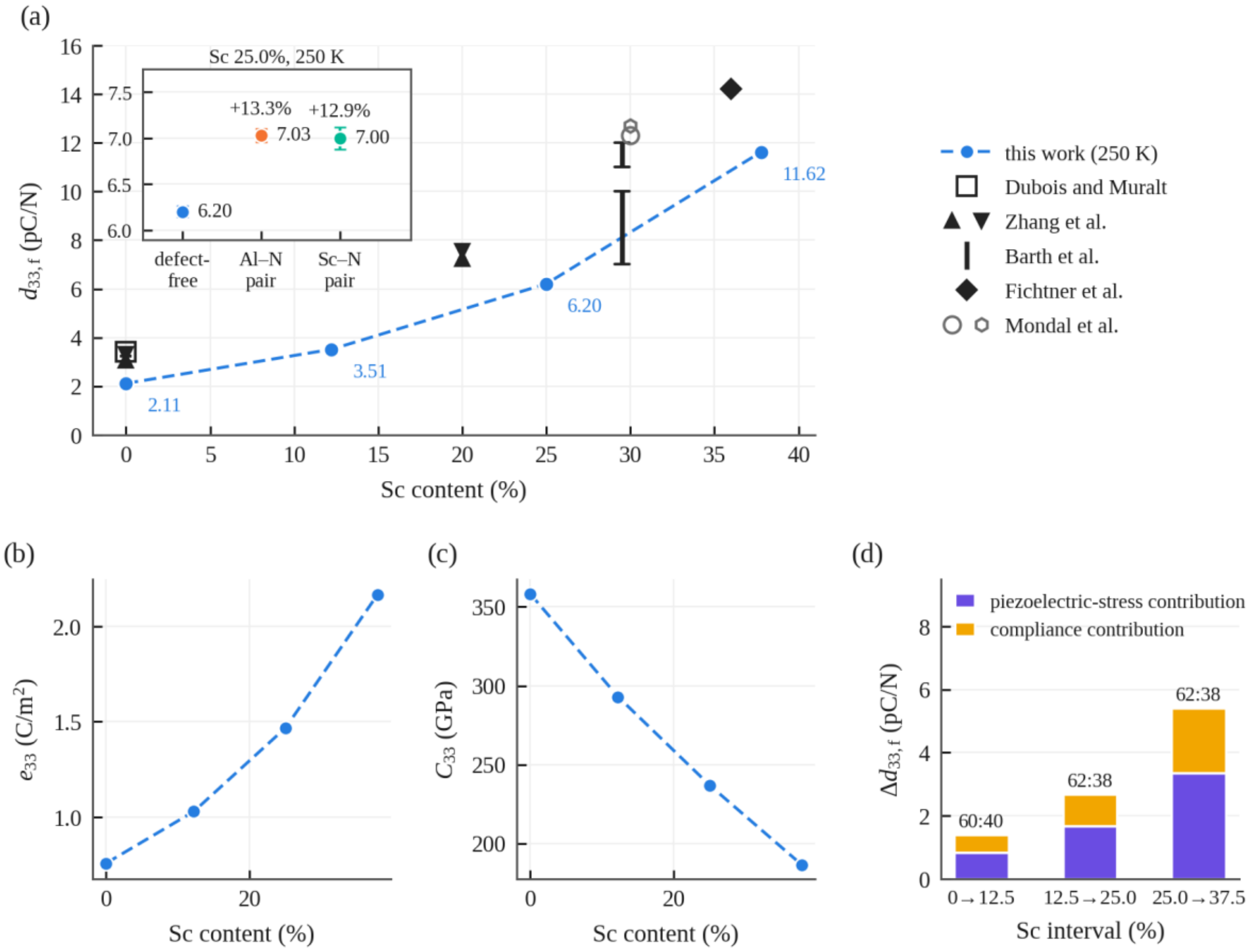

**Fig. 1.** (Color online) Composition dependence of the thin-film piezoelectric response and its decomposition. (a) $d_{33,f}$ of defect-free alloys at 250 K compared with experimental values. Calculated points are placed at the calculated compositions, and experimental points at the compositions reported in the original papers. The inset compares the 25.0% Sc host with the representative vacancy pairs. Experimental data: the AlN thin-film coefficient measured by Dubois and Muralt with a double-beam laser interferometer;[52] the thin-film coefficients obtained by Zhang et al. from finite-element analysis including the substrate and from X-ray diffraction;[16] the range of values measured by Barth et al., including electrode-size correction;[49] the corrected coefficient of Fichtner et al.;[51] and the as-deposited values of Mondal et al. measured by piezoresponse force microscopy (PFM) and laser Doppler vibrometry (LDV).[50] The vertical lines for Barth et al. indicate the range of measured values, not an SD. The measured quantities and correction conditions are listed in Table S2. (b) $e_{33}$, (c) $C_{33}$, and (d) partition of the coefficient difference between adjacent compositions into the piezoelectric-stress and compliance terms [Eq. (4)]. Error bars for the calculations are SDs over three independent MD runs. The numbers above the bars give the fraction of the coefficient difference accounted for by each term.

reproduced the experimental trend that $d_{33,f}$ increases with Sc concentration [Fig. 1(a)]. The coefficients at Sc concentrations of 0, 12.5, 25.0, and 37.5% were 2.11, 3.51, 6.20, and 11.62 pC/N, respectively; at the highest Sc concentration, $d_{33,f}$ reached approximately 5.5 times that of AlN (Table S1). The calculations captured not only the direction of the increase with composition but also the magnitude of the response, from a few pC/N in AlN to above 10 pC/N in high-Sc films.[16,49–52]

The absolute differences depend on the composition and on the experimental series. For AlN, where the compositions match, the calculated value of 2.11 pC/N is approximately 31%–38% smaller than the experimental values of 3.06–3.40 pC/N. On the high-Sc side, the calculated value of 11.62 pC/N at 37.5% Sc lies at the upper end of the range reported for approximately 29.5% Sc and reaches approximately 82% of the value of 14.22 pC/N measured at 36% Sc, the closest composition. The latter two comparisons involve samples that differ in composition, deposition conditions, and measurement method, and therefore compare only the magnitude of the response (Table S2). Accordingly, Fig. 1(a) supports the reproduction of the effect of Sc alloying and of the magnitude of the coefficient in the technologically relevant composition range.

The physical origin of this agreement can be assessed by decomposing the response into elastic and polarization parts. Sc alloying increased $e_{33}$ and simultaneously decreased $C_{33}$; in every composition interval, both the increased polarization response and the increased compliance contributed to the enhancement [Figs. 1(b)–1(d)]. Thus, the calculations reproduce not only the increase in the coefficient but also the enhancement mechanism obtained from first-principles calculations, in which an increased strain sensitivity of the internal structure acts together with longitudinal softening.[12–14]

For AlN at 0 K, the internal-strain contribution was 1.89 $C/m^2$ in this work, within approximately 2% of the corresponding internal-relaxation term of 1.93 $C/m^2$ obtained by Bernardini et al.[22] (Fig. S3). The difference in the total $e_{33}$ appears mainly in the clamped-ion term and in a cross term arising from the BEC–displacement approximation (Sect. 2.4). By capturing both the experimental composition dependence and the internal-displacement response obtained from first-principles calculations, we establish a baseline in which Sc alloying raises the piezoelectric coefficient through both polarization and elastic responses. Using this baseline, Sect. 3.2 examines which response is responsible for the additional enhancement when vacancy pairs are introduced into the same host.

## 3.2 Similar enhancements from two different combinations of responses

The representative Al–N and Sc–N pairs, created in the same 25.0% Sc host, increased $d_{33,f}$ at 250 K by 13.3% and 12.9%, respectively [Fig. 2(a)]. Changes in the equilibrium in-plane dimensions caused by the defects could also contribute to this enhancement; however, the difference between the host-clamped and in-plane-relaxed cells was at most 0.04 pC/N for both pairs (Table S3), smaller than the increase of 0.80–0.83 pC/N caused by introducing the vacancy pairs. The enhancement in the representative configurations is therefore a response of the defect structure that appears regardless of whether in-plane dimensional changes of this magnitude are allowed.

The similar coefficients of the two pairs result from compensating differences in the polarization and elastic responses. The decrease in $C_{33}$ is approximately 4.5% for the Al–N pair, larger than the approximately 2.4% decrease for the Sc–N pair, whereas the increase in $e_{33}$ is approximately 10.1% for the Sc–N pair, larger than the approximately 8.2% increase for the Al–N pair [Fig. 2(c)]. Consequently, the compliance term accounts for a relatively large fraction of the enhancement for the Al–N pair, whereas the piezoelectric-stress term accounts for most of the enhancement for the Sc–N pair [Fig. 2(b)]. Thus, even when similar coefficient increases are obtained in the same host, which response leaves room for further improvement depends on the vacancy-pair type.

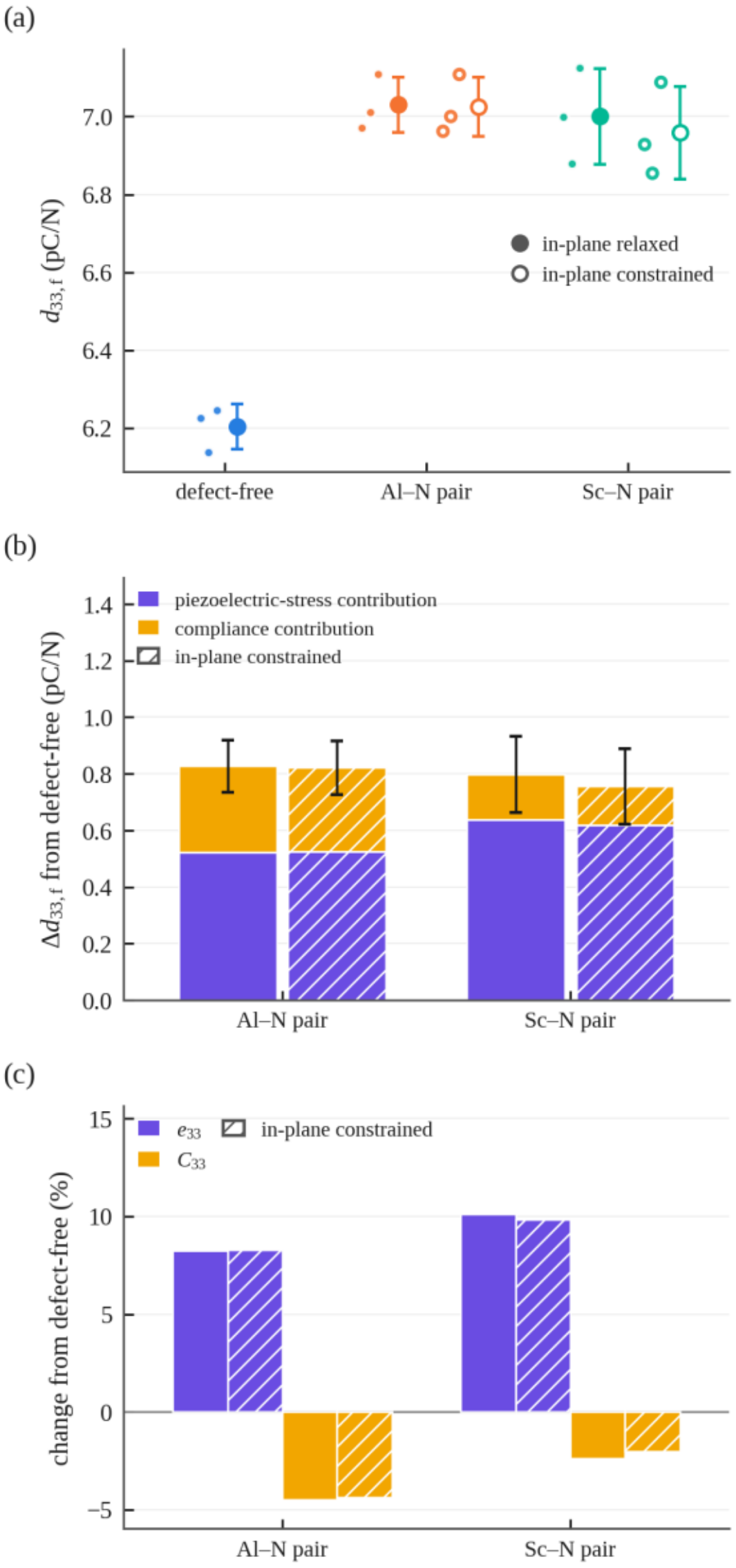

**Fig. 2.** (Color online) Piezoelectric enhancement by the representative Schottky vacancy pairs in the 25.0% Sc host. (a) $d_{33,f}$ at 250 K of the host and the Al–N and Sc–N pairs; the vacancy positions are shown in Fig. S1. Filled symbols denote in-plane-relaxed cells, and open symbols denote host-clamped cells. All coefficients were evaluated under the thin-film condition with fixed incremental in-plane strains. Small dots represent individual MD runs, and large symbols with error bars represent means and SDs. (b) Decomposition of the coefficient difference from the host [Eq. (4)]. Error bars are the root sum of squares of the SDs of independent host and defect runs. (c) Relative changes in $e_{33}$ and $C_{33}$ with respect to the host. Hatched bars denote host-clamped cells.

This increase brings the calculated defect-free values closer to the thin-film experimental values used for comparison. Because the experiments differ in composition and film condition, the increase indicates how much the selected local defect environment can add to the response of the host. Combining the composition effect obtained in Fig. 1(d) with this increase within the same host clarifies the respective roles of alloy composition and local structure in tuning the piezoelectric response.

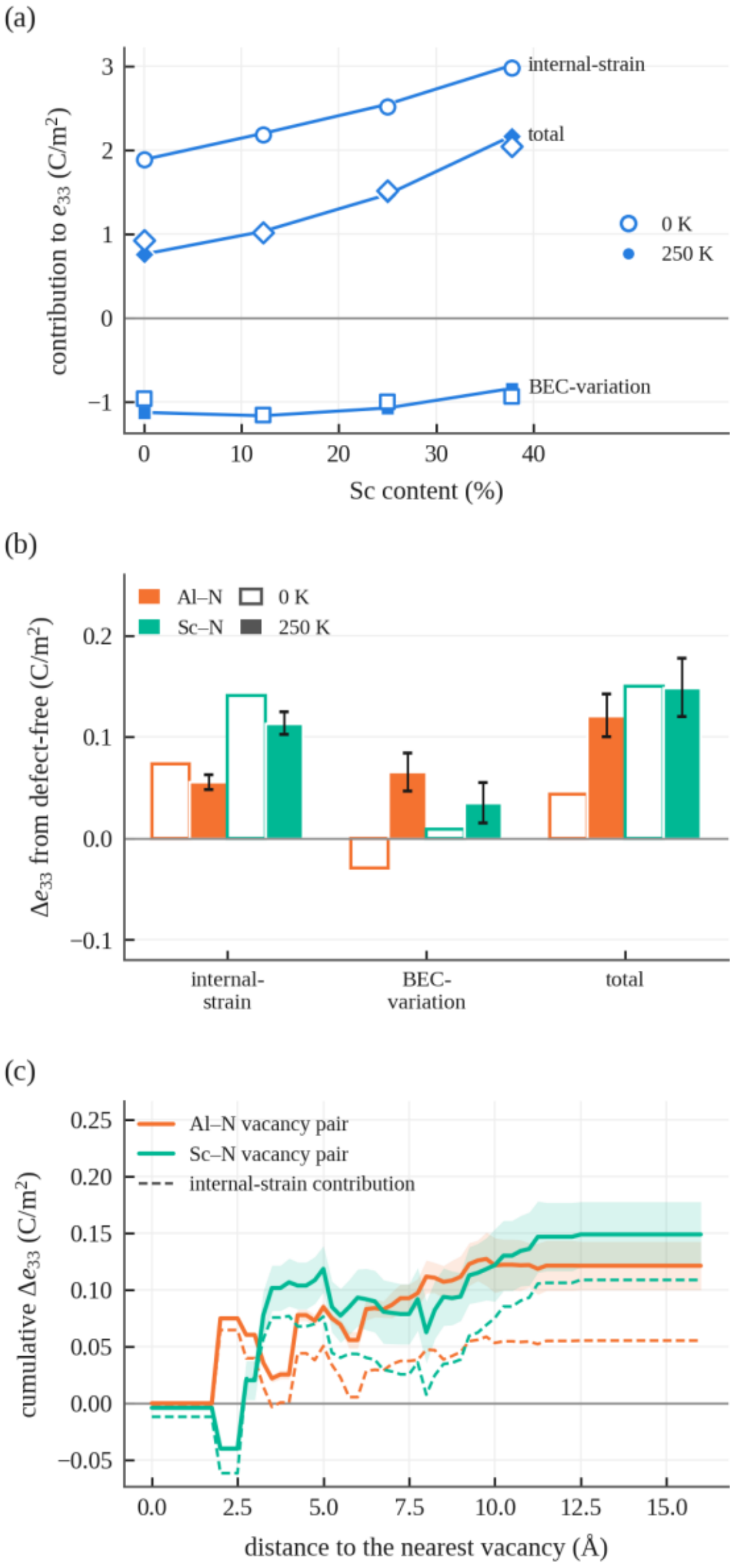

**Fig. 3.** (Color online) Decomposition of the polarization response and its spatial distribution around the vacancy pairs. (a) Composition dependence of $e_{33}$ and its contributions for the defect-free alloys. Open symbols: 0 K; filled symbols: 250 K. (b) Defect-induced changes in each contribution and in the total. The internal-strain contribution includes the mean-displacement and geometric terms, and the BEC-variation contribution includes the mean-BEC and covariance terms. Error bars at 250 K were obtained for each contribution, computed as the sum of its terms, by combining the defect and host SDs in quadrature. (c) Cumulative sum of the atom-resolved defect-induced change in $e_{33}$ at 250 K as a function of the distance to the nearer of the two vacancies. Solid lines: total; dashed lines: internal-strain contribution; bands: spread of the total. The conventions for distances and atom correspondence are given in Sect. 2.4.

### 3.3 Temperature dependence of the polarization response and its redistribution around vacancy pairs

Both Sc alloying and vacancy-pair introduction can raise $e_{33}$, but the decomposition shows that the enhancement appears in different contributions. In the defect-free composition series, the internal-strain contribution increases with Sc concentration, and the BEC-variation contribution partly cancels this positive response [Fig. 3(a)]. For both representative pairs, the defect-induced increase in the internal-strain contribution differs by no more than 0.03 C/m$^2$ between 0 K and 250 K, whereas the defect-induced change in the BEC-variation contribution shifts upward, from negative (Al–N) or nearly zero (Sc–N) at 0 K to positive at 250 K [Fig. 3(b), Table S4]. Hence, for the Al–N pair, the larger polarization enhancement at 250 K than at 0 K arises mainly not from a further increase in the internal-strain contribution but from a shift of the BEC-variation contribution toward enhancement. For the Sc–N pair, this shift is offset by a smaller internal-strain contribution at 250 K, and the enhancement of the coefficient is similar at the two temperatures. Here, the BEC-variation contribution includes both the strain response of the mean BECs and the change in the BEC−displacement covariance along thermal trajectories. The temperature dependence of the total coefficients is shown in Fig. S4.

The defect type also affects the distance range over which the polarization contributions arise. For the Al–N pair, part of the positive contribution in the nearest distance shell is cancelled by a negative contribution in the 2.6–4 Å shell. For the Sc–N pair, the 2.6–4 Å shell and the region beyond 8 Å also support the polarization increase [Figs. 3(c) and S5(a)]. Notably, the ranking of the two pairs based only on the near-neighbor contributions is reversed when the outer atoms are included. Indeed, compared with the corresponding host sites, the $c$-axis displacement responses of atoms near the vacancies show both increases and decreases [Fig. S5(b)]. This comparison explains the larger increase in $e_{33}$ for the representative Sc–N pair in Fig. 2 in terms of contributions distributed over multiple distance shells rather than only those from the nearest bonds. These spatial conclusions are based on the two representative configurations for which the atom-resolved decomposition was performed.

### 3.4 Configuration-dependent polarization response separating enhancement from

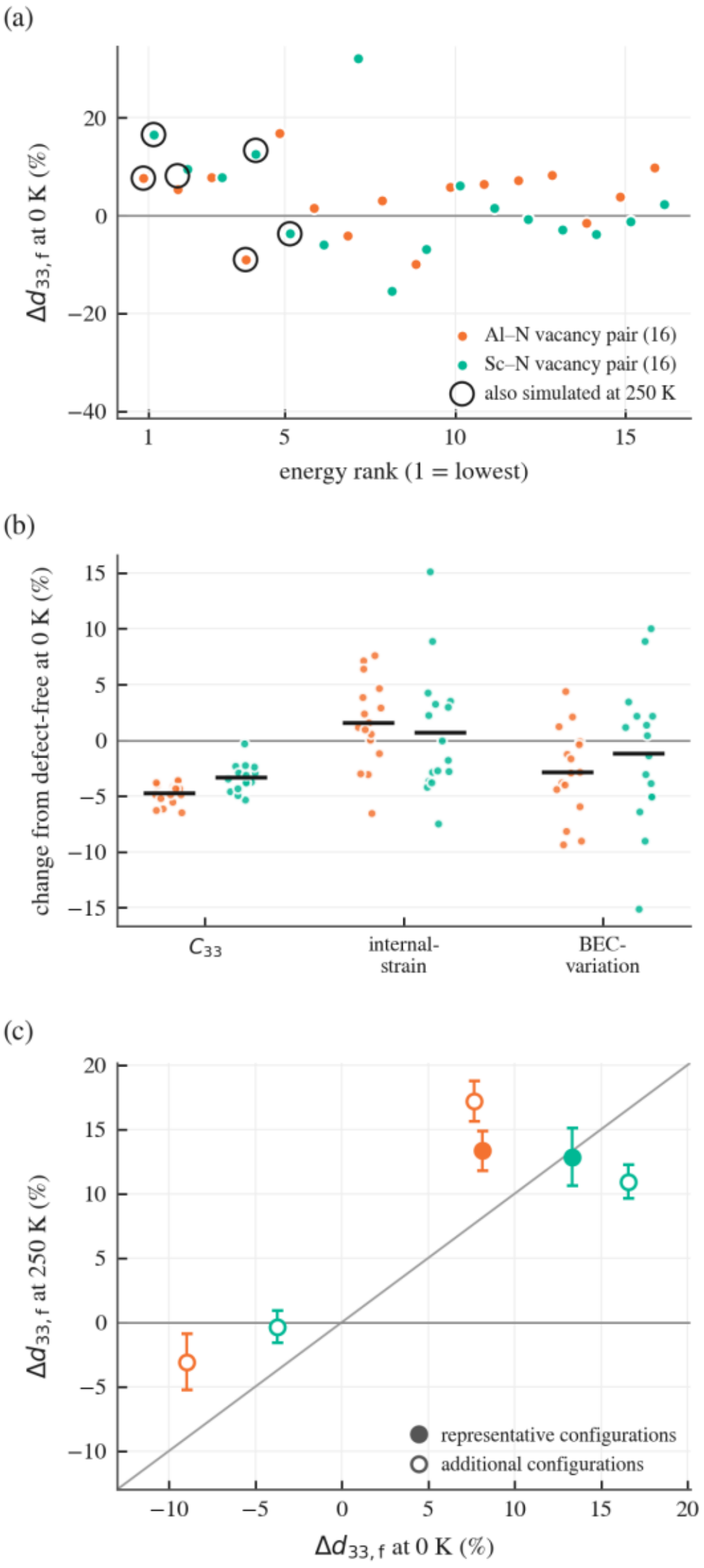

**Fig. 4.** (Color online) Configuration dependence of the piezoelectric response. (a) Relative change in $d_{33,f}$ at 0 K for 16 Al–N and 16 Sc–N configurations. Energy ranks are ordered, for each pair type, by the energy after relaxation of the atomic positions and the cell. Circled markers indicate the six configurations also analyzed at 250 K, including the representative Al–N pair (second after full relaxation) and Sc–N pair (fourth after full relaxation) selected in the preliminary screening. (b) Distributions of the changes in $C_{33}$, the internal-strain contribution, and the BEC-variation contribution. The change in $C_{33}$ is normalized by $C_{33}$ of the host, and the changes in the polarization contributions are normalized by the total $e_{33}$ of the host. Horizontal bars indicate arithmetic means over configurations. (c) Comparison of the relative changes in $d_{33,f}$ at 0 K and 250 K. Filled symbols: representative configurations; open symbols: additional configurations; gray line: equal change at both temperatures. Error bars for the representative configurations propagate the spread between independent runs; those for the additional configurations are a combined measure propagating the time-block SE and the run-to-run SD of the host. The numbers of runs are given in Table S5, and the definitions in Sect. 2.4.

reduction

Among the 32 configurations compared at 0 K, all showed a decrease in $C_{33}$, but $d_{33,f}$ increased in only 12 of the 16 Al–N configurations and 8 of the 16 Sc–N configurations [Figs. 4(a) and 4(b)]. This result demonstrates, within the same host, that softening alone does not identify enhancement. Moreover, the coefficient change does not vary monotonically with the energy rank after relaxation for either pair type. Low energy can serve as a criterion for selecting candidate structures, but the functional response must be evaluated separately.

These increases and decreases can be understood by comparing the relative changes in $e_{33}$ and $C_{33}$ with respect to the host. Within the longitudinal approximation $d_{33,f} \approx e_{33}/C_{33}$ (Sect. 2.3) and for positive $C_{33}$, a defect increases the coefficient if the relative change in $e_{33}$ exceeds that in $C_{33}$. For example, when $e_{33}$ decreases together with $C_{33}$, the reduced polarization response can offset the gain from softening. In Fig. 4(b), $C_{33}$ consistently decreases, whereas the internal-strain and BEC-variation contributions vary among configurations. Because both polarization contributions are normalized by the total $e_{33}$ of the host, their sum can be compared directly with the relative change in $C_{33}$, so that the increase or decrease for each configuration can be interpreted on a common basis. This analysis suggests a design strategy that complements the element substitution pursued for enhancing AlN-based piezoelectrics:[53] selecting local configurations that maintain or increase the polarization response within the same host.

At 250 K as well, Al–N pairs yielded both a configuration with an increase of approximately 17% and one with a decrease of approximately 3% [Fig. 4(c), Table S5]. Thus, the finding that the pair type alone does not determine enhancement or reduction also holds for the configurations examined at finite temperature. Figure S6 shows that, for five of the six configurations, the absolute difference in the defect-induced internal-strain contribution between 0 K and 250 K is 0.014–0.030 $C/m^2$, whereas the BEC-variation contribution changes sign between 0 K and 250 K for some configurations. Even for configurations in which an auxiliary estimate that varies only the internal-strain contribution and $C_{33}$ [Eq. (7)] gives similar values at both temperatures, the BEC-variation contribution must be evaluated to obtain the total coefficient. Together with the spatial decomposition for the representative configurations, these results indicate that selecting defect configurations requires evaluating both how much softening results from the missing bonds and how the resulting deformation is distributed into the polarization response of the surrounding atoms.

## 4. Conclusions

The piezoelectric response of ScAlN can be enhanced through the local environment of vacancy pairs without changing the Sc concentration. In the defect-free composition series, the increased polarization response and the elastic softening accompanying Sc alloying acted together to produce the experimentally observed increase in the piezoelectric coefficient. Using this composition effect as a baseline, we compared defects introduced into the same 25.0% Sc host: at 250 K, the representative Al–N and Sc–N pairs both enhanced $d_{33,\mathrm{f}}$ by approximately 13%. The softening contribution was relatively large for the Al–N pair, whereas the polarization change per unit strain was larger for the Sc–N pair. The main finding of this comparison is that similar piezoelectric enhancements can be achieved through different combinations of elastic and polarization responses.

Combining the MLFF with the structure-dependent BEC model allowed the macroscopic coefficient differences to be linked to atomic-level responses. The polarization increase for the representative Sc–N pair was not determined solely by the atoms nearest to the vacancies but was supported by positive contributions from outer distance shells. For the representative Al–N pair, part of the positive near-neighbor contribution was cancelled by an outer shell. The difference in the polarization response between the vacancy-pair types can thus be explained by summing the responses of many atoms surrounding the vacancies.

Among the 32 configurations compared at 0 K, $C_{33}$ decreased in all cases, but the piezoelectric coefficient increased or decreased depending on the configuration. At 250 K, both enhancement and reduction were also found for the same pair type. The design implication of these comparisons is that the magnitude of softening and the extent to which the resulting deformation is converted into a polarization change through the surrounding atoms must be evaluated together. Tuning the host response through the Sc concentration and further selecting the vacancy-pair type and the surrounding atomic arrangement provide a guideline for further enhancing the response of a given alloy host.

## Acknowledgments

This study was supported by the Ministry of Education, Culture, Sports, Science and Technology (MEXT, 26K22608, 26K01205, 25K24645). P.-Y.C. acknowledges support from JST SPRING (Grant No. JPMJSP2108). The computations were performed using resources provided by Genkai, the Research Institute for Information Technology, Kyushu University.

# Supplementary Data

# Piezoelectric enhancement in ScAlN by Schottky vacancy pairs: Elastic softening and configuration-dependent polarization response

Ryotaro Sahashi[1], Po-Yen Chen[1], and Teruyasu Mizoguchi[1,2*]

[1] *Department of Materials Engineering, The University of Tokyo, Bunkyo, Tokyo 113-8656, Japan*

[2] *Institute of Industrial Science, The University of Tokyo, Meguro, Tokyo 153-8505, Japan*

[*]E-mail: teru@iis.u-tokyo.ac.jp

# S1. Representative vacancy-pair configurations

Figure S1 shows the positions and local structures of the representative Al–N and Sc–N Schottky vacancy pairs analyzed at 250 K in the main text. The structures are shown immediately after removal of the two atoms from the 25.0% Sc host. After full relaxation, these configurations rank second (Al–N) and fourth (Sc–N) in energy among the configurations of each type [Fig. 4(a) of the main text].

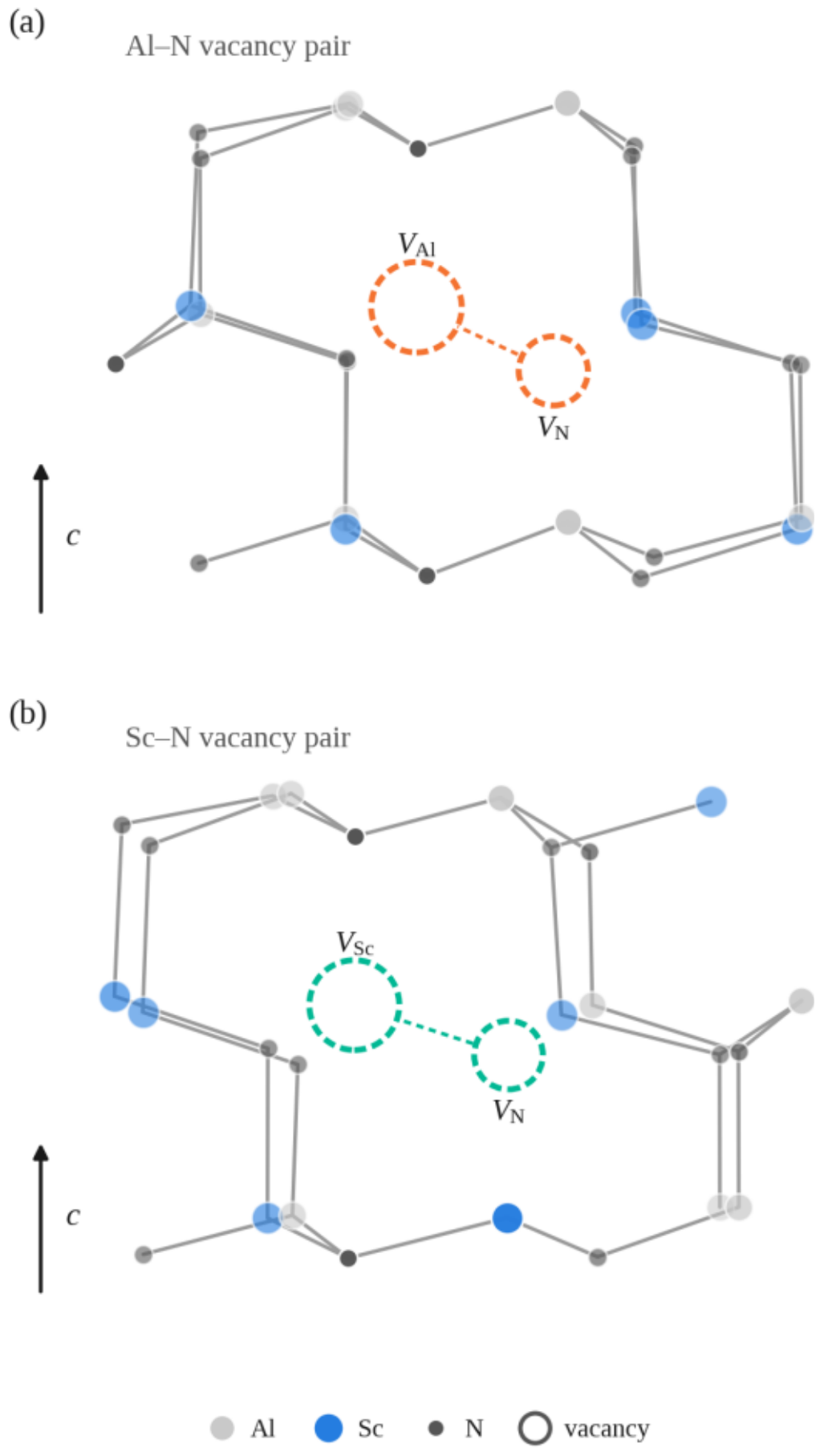

Fig. S1. (Color online) Positions and local structures of the representative Schottky vacancy pairs: (a) Al–N pair and (b) Sc–N pair. Shown are the configurations immediately after removing the two target atoms from the 25.0% Sc defect-free SQS, whose atomic coordinates were relaxed at 0 K in a fixed cell to a maximum force below $5 \times 10^{-4}$ eV/Å. Light gray, blue, and dark gray spheres represent Al, Sc, and N, respectively; dashed circles indicate the cation and nitrogen vacancies, and the dashed line connecting them indicates the removed bond. Gray lines show cation–N connections shorter than 2.35 Å in the host, and the arrow indicates the direction of the $c$-axis lattice vector. The displayed region contains atoms within 4.6 Å of the vacancy-pair center and within ±1.9 Å of the plane containing the $c$ axis and the removed bond.

# S2. Accuracy of the energy, force, and BEC models

Figure S2 compares the density functional theory (DFT) energies and atomic forces with the predictions of the machine-learning force field (MLFF), and the Born effective charges (BECs) obtained by density functional perturbation theory with the predictions of the BEC model, for the test sets described in Sect. 2.2 of the main text. The mean absolute error (MAE) of the energy was 0.04 meV/atom for the host and the Al–N pair structures and 0.06 meV/atom for the Sc–N pair structures. The MAEs of the forces were 5.2, 8.2, and 8.1 meV/Å, respectively. The element-resolved MAEs of the BECs (host, Al–N pair, and Sc–N pair structures) were 0.011, 0.018, and 0.020$e$ for Al; 0.019, 0.028, and 0.028$e$ for Sc; and 0.014, 0.021, and 0.022$e$ for N.

Because the BEC tensors contain both diagonal and off-diagonal components, the clusters near zero and at finite values in the scatter plots correspond to different groups of components. The applicability of the model was therefore assessed from the component-resolved distributions in addition to the small MAE over all components. The Equivar model is constructed so that the predicted BECs transform correctly as tensors under rotation of the atomic structure.[1] Using these structure-dependent tensors, the response analysis retains both the direction of the atomic displacements and their charge weighting.

# S3. Piezoelectric coefficients and comparison with experiments

## S3.1 Coefficients of the main systems

Table S1 lists the thin-film piezoelectric coefficients $d_{33,f}$ at 250 K of the defect-free composition series and of the representative vacancy pairs in the two reference cells, which are plotted in Figs. 1(a) and 2(a) of the main text.

Coefficient differences were calculated from unrounded means. The reported differences of 0.83 ± 0.09 and 0.80 ± 0.14 pC/N for the in-plane-relaxed cells may therefore differ from the differences between the two-decimal values in Table S1. For the host-clamped cells, the differences are 0.82 ± 0.10 and 0.76 ± 0.13 pC/N.

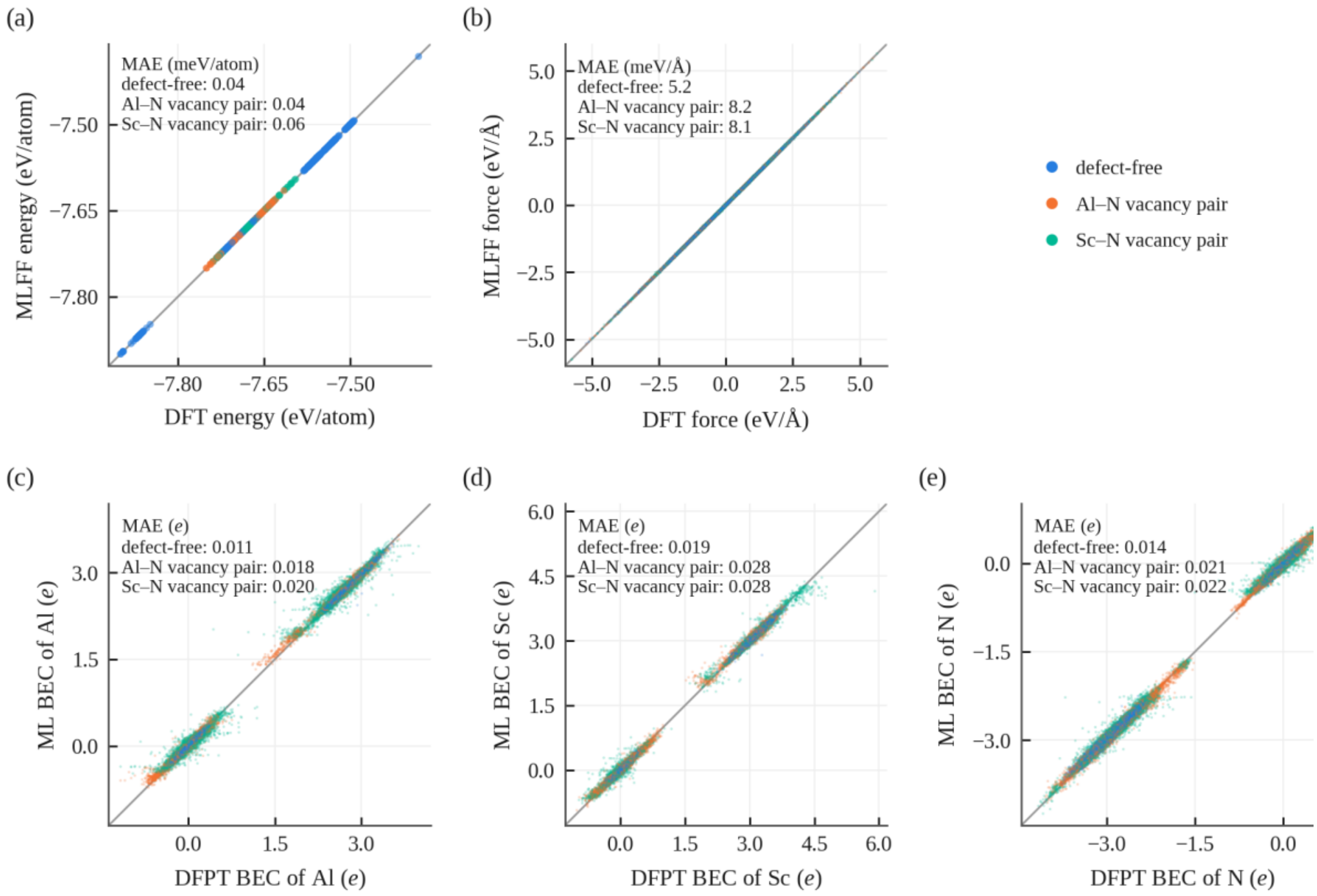

Fig. S2. (Color online) Comparison of model predictions with first-principles values for (a) the total energy per atom, (b) atomic force components, and BEC tensor components of (c) Al, (d) Sc, and (e) N. Blue, orange, and green denote defect-free, Al–N pair, and Sc–N pair structures, respectively. Gray lines indicate perfect agreement. The MAE is given in each panel. The dataset composition is described in Sect. 2.2 of the main text.

**Table S1.** Thin-film piezoelectric coefficients $d_{33,\mathrm{f}}$ of the main systems at 250 K. Values are means ± standard deviations (SDs) over three independent molecular dynamics (MD) runs. Enhancement ratios are relative to the 25.0% Sc host; their spreads were obtained as described in Sect. 2.4 of the main text.

| System | Reference cell | $d_{33,\mathrm{f}}$ (pC/N) | Enhancement relative to host (%) |
| --- | --- | --- | --- |
| AlN | Equilibrium cell | 2.11 ± 0.03 | — |
| 12.5% Sc | Equilibrium cell | 3.51 ± 0.03 | — |
| 25.0% Sc (host) | Equilibrium cell | 6.20 ± 0.06 | — |
| 37.5% Sc | Equilibrium cell | 11.62 ± 0.06 | — |
| Representative Al–N pair | In-plane-relaxed | 7.03 ± 0.07 | 13.3 ± 1.6 |
| Representative Sc–N pair | In-plane-relaxed | 7.00 ± 0.12 | 12.9 ± 2.2 |
| Representative Al–N pair | Host-clamped | 7.02 ± 0.08 | 13.2 ± 1.6 |
| Representative Sc–N pair | Host-clamped | 6.96 ± 0.12 | 12.2 ± 2.2 |

### S3.2 Experimental values used for comparison

Table S2 summarizes the experimental values adopted in Fig. 1(a) of the main text, together with the measured quantity, method, and correction conditions. Film coefficients affected by in-plane clamping were distinguished from the free-bulk $d_{33}$. Zhang et al. obtained material coefficients from laser Doppler vibrometry (LDV) and the finite-element method (FEM), converted them to $d_{33,\mathrm{f}}$ using relations that include substrate clamping, and measured the lattice strain of the films by X-ray diffraction (XRD).[2] We adopted their thin-film values. The values of Barth et al. are ranges that depend on the deposition conditions and the measurement position in the film plane, and the vertical lines in Fig. 1(a) of the main text should not be interpreted as SDs.[3] For Fichtner et al., we used the values corrected for electrode area and substrate deformation given in the supplementary material of the publicly available author manuscript.[4] For Mondal et al., we adopted the as-deposited values; annealed samples were not included in the comparison set.[5] For Dubois and Muralt,[6] the error bars in

**Table S2.** Experimental piezoelectric coefficients adopted in Fig. 1(a) of the main text. The units pm/V and pC/N are numerically equivalent for piezoelectric coefficients. Sc fractions are those reported in the original papers. DBLI, double-beam laser interferometry; PFM, piezoresponse force microscopy.

| Source | Sc fraction (%) | Adopted value (pC/N or pm/V) | Quantity, method, and correction | Location in source |
| --- | --- | --- | --- | --- |
| Dubois and Muralt[6] | 0 | 3.40 ± 0.17 | Thin-film coefficient of AlN on Pt-coated Si; DBLI, 10 kHz | Table I, Fig. 1 |
| Zhang et al. [2] | 0 | 3.061 | Material coefficients from LDV–FEM converted to thin-film $d_{33,\mathrm{f}}$ | Sect. 3.1, Table 5 |
| Zhang et al. [2] | 0 | 3.335 | Lattice strain under electric field by XRD | Sect. 3.2, Table 5 |
| Zhang et al. [2] | 20 | 7.220 | LDV–FEM, thin-film $d_{33,\mathrm{f}}$ | Sect. 3.1, Table 5 |
| Zhang et al. [2] | 20 | 7.560 | XRD under electric field | Sect. 3.2, Table 5 |
| Barth et al.[3] | 29.5 ± 0.5 (main region) | 7–10 | DBLI with electrode-size correction; position-dependent range (deposition condition 1) | Sect. 3.2, Fig. 6 |
| Barth et al.[3] | 29.5 ± 0.5 (main region) | 11–12 | Same as above (deposition condition 2) | Sect. 3.2, Fig. 6 |
| Fichtner et al.[4] | 36 | 14.22 | $d_{33,\mathrm{f}}$ corrected for electrode area and substrate deformation | SI of author manuscript, PDF p. 18 |
| Mondal et al.[5] | ~30 | 12.30 | As-deposited; PFM; no clamping correction to the free-bulk value | Results, Fig. 2 |
| Mondal et al.[5] | ~30 | 12.70 | As-deposited; LDV, 20 kHz, 10 V | Results and Methods |

Fig. 1 of the original paper represent SDs of repeated measurements; Fig. 1(a) of the main text shows the central value given in their Table I.

By retaining the sample composition, measurement method, and clamping correction of each source, the comparison evaluates the composition trend and the magnitude of the calculated response.

## S4. Dependence on the reference cell

Table S3 compares the two reference-cell preparations of the representative vacancy pairs. The paired differences between the host-clamped and in-plane-relaxed cells were −0.01 ± 0.01 pC/N for the Al–N pair and −0.04 ± 0.02 pC/N for the Sc–N pair, smaller than the defect-induced increases of 0.76–0.83 pC/N (Table S1).

**Table S3.** Coefficient differences between the two reference-cell preparations for the same defect. For each run, the coefficient of the in-plane-relaxed cell was subtracted from that of the host-clamped cell. Differences were calculated from values before rounding. Unit: pC/N.

| Vacancy pair | Paired difference (mean ± SD) | Number of runs |
| --- | --- | --- |
| Representative Al–N | −0.01 ± 0.01 | 3 |
| Representative Sc–N | −0.04 ± 0.02 | 3 |

## S5. Decomposition of the polarization response

## S5.1 Comparison with first-principles results for AlN

Figure S3 compares the 0 K decomposition of $e_{33}$ for AlN, defined in Sect. 2.4 of the main text, with the first-principles values of Bernardini et al.[7] The internal-strain contribution of 1.89 $C/m^2$ obtained here is close to their internal-relaxation term of approximately 1.93 $C/m^2$. The values of $Z_{33}^{*}$ of Al are 2.67 here and 2.70 in their work; the internal parameter $u$ is 0.382 and 0.380; and $du/d\eta_3$ is −0.187 and −0.18. These quantities compare the local displacement and its charge weighting.

The total response is 0.92 $C/m^2$ in this work and 1.46 $C/m^2$ in the work of Bernardini et al. In our decomposition, the total consists of the clamped-ion term (−0.68 $C/m^2$), the internal-strain term (1.89 $C/m^2$), and the cross term (−0.29 $C/m^2$), whereas the clamped-ion term of Bernardini et al. is −0.47 $C/m^2$. The difference in the total response therefore appears mainly in the clamped-ion term and in the cross term, which represents the residual of the approximation in which structure-dependent BECs are multiplied by displacements.

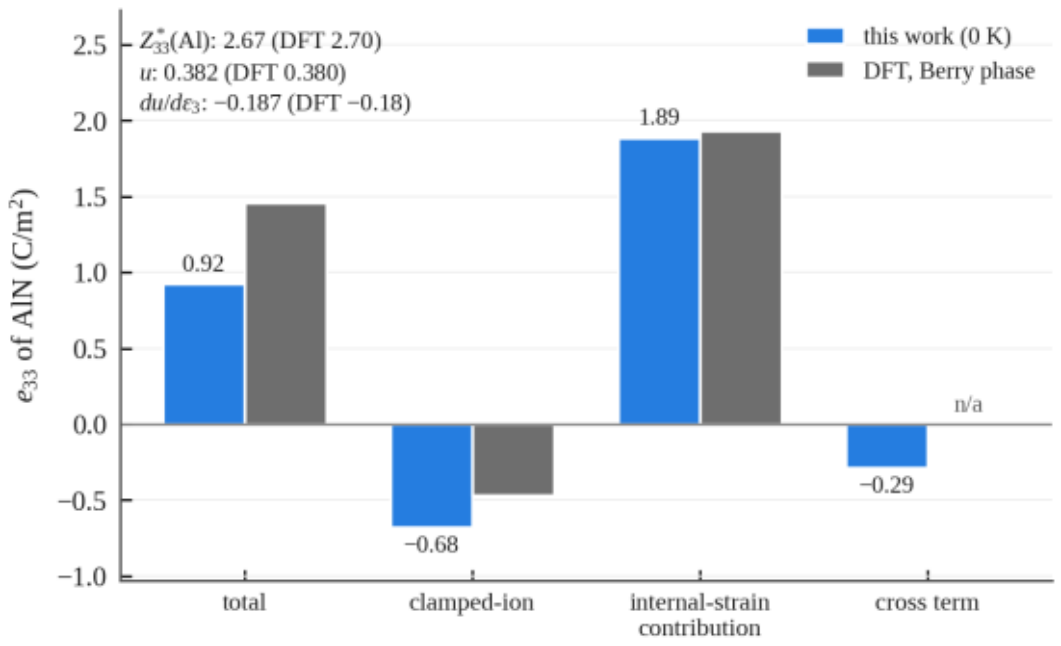

Fig. S3. (Color online) Decomposition of the 0 K piezoelectric stress coefficient $e_{33}$ of AlN: comparison between the BEC–displacement approximation of this work and the Berry-phase calculation of Bernardini et al.[7] The total response, the clamped-ion term, the internal-strain term, and the cross term of this work are shown. Each term corresponds to the operational decomposition of the polarization approximation described in Sect. 2.4 of the main text. Entries without an independent counterpart in the original paper are left blank. The insets compare $Z_{33}^{*}$ of Al, the internal parameter $u$, and its derivative with respect to the longitudinal strain.

## S5.2 Comparison between 0 K and 250 K

Table S4 compares, for the representative configurations, the defect-induced changes in the polarization contributions, the relative change in $C_{33}$, and the enhancement of $d_{33,f}$ at 0 K and 250 K, together with the auxiliary estimate of Eq. (7) in the main text. For both pairs, the defect-induced change in the internal-strain contribution differs by less than 0.03 $C/m^2$ between the two temperatures, whereas the defect-induced change in the BEC-variation contribution increases from a negative (Al–N) or nearly zero (Sc–N) value to a positive value. The enhancement of the total coefficient is therefore larger at 250 K for the Al–N pair, whereas for the Sc–N pair, in which the internal-strain contribution decreases slightly, it is similar at the two temperatures. Figure S4 compares the total $d_{33,\mathrm{f}}$ values at 0 K and 250 K for the defect-free composition series and the representative vacancy pairs.

**Table S4.** Comparison between 0 K and 250 K for the representative configurations. Three decimal places are retained for small differences in the contributions to allow comparison between temperatures. The uncertainties of the 250 K enhancement ratios were obtained as described in Sect. 2.4 of the main text.

| Quantity | Al–N, 0 K | Al–N, 250 K | Sc–N, 0 K | Sc–N, 250 K |
| --- | --- | --- | --- | --- |
| Defect-induced change in internal-strain contribution ($C/m^2$) | 0.073 | 0.056 | 0.140 | 0.114 |
| Defect-induced change in BEC-variation contribution ($C/m^2$) | −0.029 | 0.065 | 0.009 | 0.035 |
| Relative change in $C_{33}$ (%) | −4.88 | −4.48 | −3.05 | −2.36 |
| Enhancement of total $d_{33,f}$ (%) | 8.2 | 13.3 ± 1.6 | 13.3 | 12.9 ± 2.2 |
| Auxiliary estimate from Eq. (7) of the main text (%) | 10.2 | 8.7 | 12.7 | 10.3 |

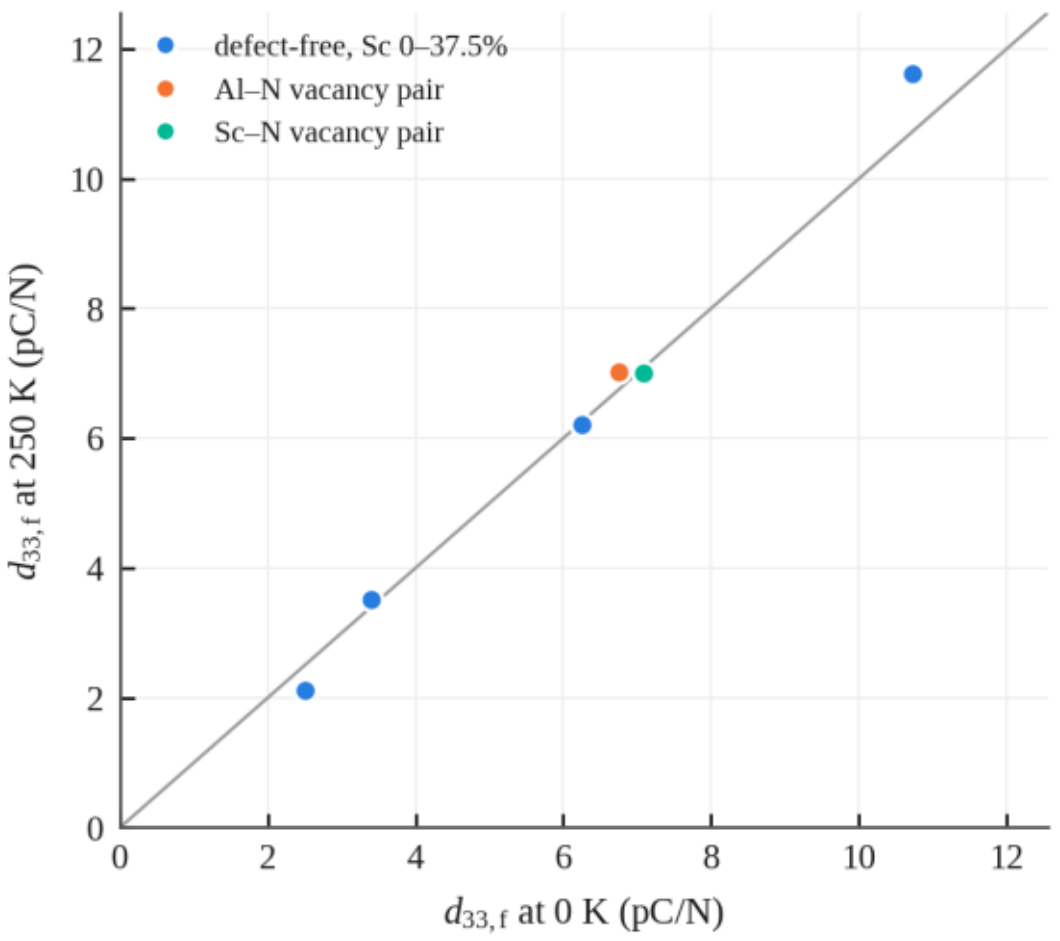

Fig. S4. (Color online) Thin-film piezoelectric coefficients $d_{33,f}$ at 0 K and 250 K for the defect-free composition series and the representative vacancy pairs. Each point shows the coefficient at the respective temperature and cell condition, and the gray line indicates equal values at both temperatures. This figure evaluates the temperature dependence of the total coefficient; the decomposition for each configuration is shown in Fig. S6.

# S6. Shell-resolved contributions around the vacancy pairs

Figure S5(a) shows the sums of the atom-resolved contributions defined in Sect. 2.4 of the main text within the shells 0–2.6, 2.6–4, 4–6, 6–8, and ≥8 Å of the distance to the nearer of the two vacancies. These are total contributions within each shell, not per-atom averages. Because shells with positive and negative contributions coexist, the cumulative curve in Fig. 3(c) of the main text does not vary monotonically with distance. Figure S5(b) compares the strain derivatives of the non-affine internal displacements of atoms near the vacancies with those at the corresponding host sites. Direction 3 is the $c$ axis, and the unit Å represents the displacement per unit strain.

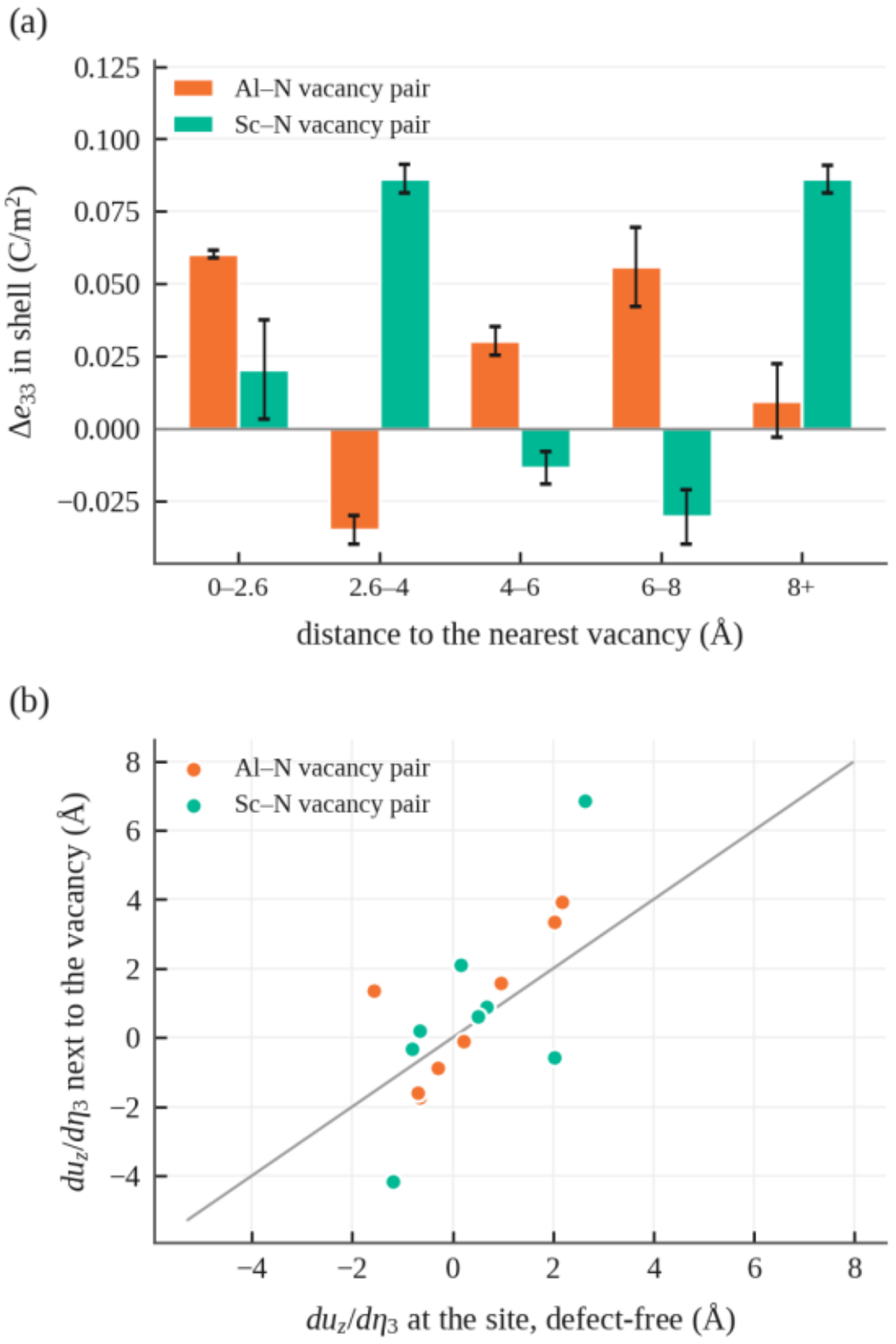

Fig. S5. (Color online) Shell-resolved contributions around the vacancy pairs and internal-displacement responses of nearby atoms. (a) Atom-resolved $\Delta e_{33}$ at 250 K summed within shells of the distance to the nearer of the two vacancies. Error bars combine the SDs of the shell contributions of the host and defective systems in quadrature. (b) $c$-axis non-affine internal-displacement gradients of atoms near the vacancies compared with those at the corresponding host sites. The gray line indicates identical responses before and after defect introduction. The definitions of distance and atom correspondence are given in Sect. 2.4 of the main text.

**Table S5.** Piezoelectric responses of the configurations analyzed at 250 K. The names are descriptive labels for correspondence with the main text; the correspondence with the structure files is recorded in the source data. Uncertainties are defined in Sect. 2.4 of the main text.

| Configuration | MD runs | Enhancement at 250 K (%) | Enhancement at 0 K (%) | Type of uncertainty |
| --- | --- | --- | --- | --- |
| Representative Al–N | 3 | 13.3 ± 1.6 | 8.2 | SDs of three defect and three host runs combined |
| Representative Sc–N | 3 | 12.9 ± 2.2 | 13.3 | Same as above |
| Additional Al–N: larger enhancement at 250 K | 1 | 17.2 ± 1.6 | 7.7 | Time-block SE combined with host run-to-run SD |
| Additional Al–N: reduction at 250 K | 1 | −3.1 ± 2.2 | −9.0 | Same as above |
| Additional Sc–N: enhancement at 250 K | 1 | 10.9 ± 1.3 | 16.6 | Same as above |
| Additional Sc–N: small change at 250 K | 1 | −0.3 ± 1.3 | −3.7 | Same as above |

# S7. Configuration dependence and comparison at finite temperature

At 0 K, $C_{33}$ decreased in all 16 Al–N and 16 Sc–N configurations, whereas $d_{33,f}$ increased in 12 and 8 configurations, respectively [Fig. 4(a) of the main text]. The configuration averages in Fig. 4(b) of the main text are arithmetic means within the sample, not thermal-equilibrium averages weighted by formation energies or occupation probabilities.

Table S5 lists the enhancements at 250 K and 0 K and the type of uncertainty for the six configurations analyzed at 250 K: the two representative configurations and two additional configurations of each type. Figure S6 compares the defect-induced changes in the polarization contributions and the auxiliary estimate between 0 K and 250 K for these configurations. For the defect-induced change in the internal-strain contribution, subtracting the 0 K value from the 250 K value gives $-0.0173$ $C/m^2$ for the representative Al–N pair and $-0.0269$ $C/m^2$ for the representative Sc–N pair. For five of the six configurations, the absolute temperature difference was 0.014–0.030 $C/m^2$, whereas the remaining Al–N configuration showed a change of $-0.0487$ $C/m^2$. These temperature differences were calculated from values before rounding to the precision shown in Table S4.

The maximum atomic displacement of 0.88 Å indicated in Fig. S6 is defined between the preliminary screening structure and the 0 K fully relaxed structure. Because the 250 K MD started from the 0 K fully relaxed structures, these displacements alone are not regarded as the cause of the temperature differences. The responses are therefore interpreted on the basis of the actual structures and time averages at each temperature.

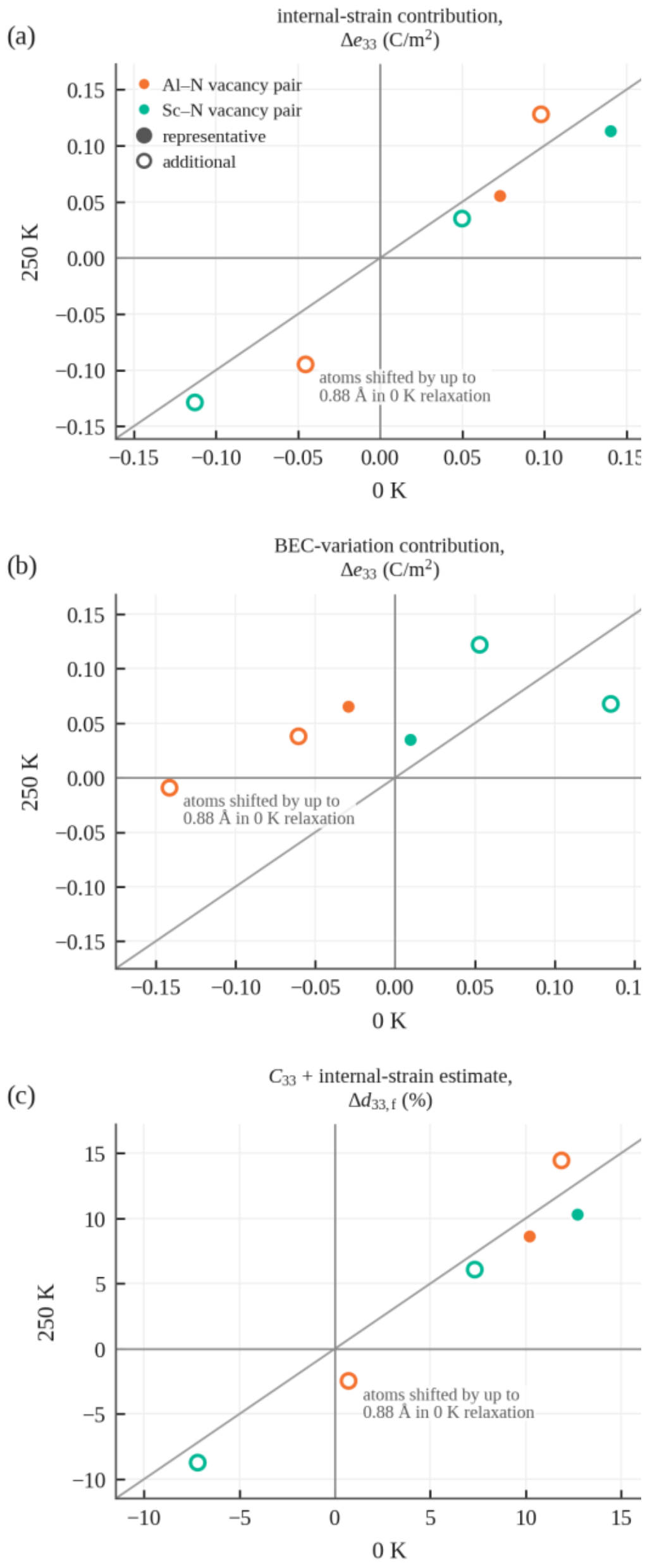

Fig. S6. (Color online) Comparison of 0 K and 250 K responses for the representative and additional configurations. (a) Defect-induced change in the internal-strain contribution, (b) defect-induced change in the BEC-variation contribution, and (c) auxiliary estimate based on the displacement and elastic sides [Eq. (7) of the main text]. Filled symbols: representative configurations; open symbols: additional configurations; gray lines: equal values at both temperatures. The value of 0.88 Å indicated in the figure is the maximum atomic displacement from the preliminary screening structure to the 0 K fully relaxed structure.